\documentclass[copyright,creativecommons]{eptcs}
\providecommand{\event}{ACL2 Workshop 2026}
\usepackage{underscore, latexsym,pifont,amsmath,amstext,amssymb,amsfonts,makeidx,url}
\title{A Formalization of Elementary Linear Algebra: Part III}
\author{David M.~Russinoff
\email{david@russinoff.com}
}
\def\titlerunning{A Formalization of Linear Algebra: Part III}
\def\authorrunning{D.M. Russinoff}

\begin{document}
\maketitle

\begin{abstract}
This is the third installment of an exposition of an ACL2 theory of elementary linear algebra, addressing finite-dimensional vector spaces and linear transformations.  Our formalization of these concepts is based on {\it constrained functions}.  In particular, the notion of a vector space is formalized by an encapsulated set of functions representing space membership, vector addition, scalar multiplcation, etc., constrained to satisfy the usual axioms.  The restriction to finite dimensions allows a close connection with the theory of matrices, which is the subject of Parts I and II.  This in turn leads to constructive definitions of various concepts that are not usually defined constructively, such as linear independence and the inverse of a linear transformation.  The computational nature of these definitions will be critical in future instantiations of the results of this paper, including applications to Galois theory and computational number theory.
\end{abstract}

\section{Introduction}\label{intro}

This is the third installment of an exposition of a developing ACL2 formalization of elementary linear algebra.  Part I \cite{linear1} deals with matrix algebra and determinants; Part II \cite{linear2} covers row reduction and its applications.  The subject of this sequel is an extension of the theory to finite-dimensional vector spaces and linear transformations.  An anticipated Part IV will address eigenvectors, characteristic polynomials, and diagonalization.

Representing algebraic structures in the first order logic of ACL2 is a challenging endeavor.  A natural approach to this problem is the use of constrained functions to represent abstract algebraic operations.  While this solution has been found to be inadequate in our studies of finite groups \cite{groups1, groups2, groups3} and algebraic field extensions \cite{fields}---both of which are more effectively represented as logical rather than metalogical objects---it has proved fruitful in our investigation of linear algebra.  Part I, which addresses the algebra of matrices over a commutative ring with unity, is based on the representation of such a ring as an encapsulation of six constrained functions: a unary predicate that recognizes elements of the ring, the binary addition and multiplication operations, the nullary additive and multiplicative identity elements, and the unary additive inverse.  The constraints on these functions are the usual ring axioms.  Part II, which focuses on matrices over a field, is based on a similar representation of an arbitrary field, the only difference being the inclusion of a multiplicative inverse and the associated axioms.

In Section~\ref{space}, we begin with an encapsulation representing an arbitrary finite-dimensional vector space over the generic field of Part II.  The constrained functions naturally include a vector recognizer, vector addition, the zero vector, the additive inverse, and scalar multiplication.  Also included is a canonical basis along with axioms that characterize it as a linearly independent spanning set.  This provides a close connection between vector spaces and matrices, which is exploited in Section~\ref{vindepp}, where we investigate properties of vector spaces related to linear independence and bases.

We shall refer informally to this abstract vector space as {\tt V} and to the underlying field as {\tt F}.  In Section~\ref{trans}, we introduce two additional encapsulated sets of functions, representing a second vector space {\tt W} and a generic linear transformation mapping {\tt V} to {\tt W}.  These serve as the foundation of an analysis of linear transformations.  Yet another encapsulation, representing an arbitrary subspace of {\tt V}, is presented in Section~\ref{subspaces}.  Two important examples of subspaces, the kernel and image of a linear transformation, are discussed in Section~\ref{kernel}.

The reader is assumed to be familiar with Parts I and II.  The proof scripts underlying all three papers may be found in the subdirectory {\tt "projects/linear/"} of the ACL2 books directory.  The file {\tt "vectors.lisp"} contains the script for Part III.

The connection between vector spaces and matrices that is inherent in this formalization enables algorithmic definitions of various concepts, objects, and processes that are not usually defined algorithmically, and proofs of their properties based on the results of Part II.  These include definitions of the following:

\begin{itemize}

\item Linear independence of a list of vectors, as well as the construction of a linear combination of a linearly dependent list that evaluates to 0 (Section~\ref{vindepp});

\item The extension of an arbitrary linearly independent list of vectors to a basis (Section~\ref{vindepp});

\item The computation of the inverse of a bijective linear transformation (Section~\ref{trans});

\item The construction of bases of the kernel and image of a linear transformation (Section~\ref{kernel}).

\end{itemize}
While these are all defined as ordinary recursive ACL2 functions, they are, of course, not directly executable, since they are built from calls to constrained functions.  However, the relevance of their constructive nature---and indeed the motivation for a formalization based on constrained functions---is that the theory may be applied to any concrete vector space of interest by functional instantiation, i.e., by substituting executable functions for the constrained functions of the theory, once these functions have been verified to satisfy the constraints.  This produces concrete functions corresponding to the constructive procedures listed above, which are executable with the efficiency of Common Lisp.  Moreover, the verified properties of these procedures are inherited by these executable functions, requiring no refinement or further proof effort.  The power of this methodology is demonstrated in its application to algebraic field extensions, as described in a companion paper in this workshop \cite{fields}.

Many proof systems include libraries of formalized linear algebra, but most are abstract developments with limited algorithmic content \cite{lean, harrison, isabelle, mizar}.  A notable exception is the computational linear algebra library of Coq, initiated by Gonthier \cite{gonthier} and further developed by Cano et al.~\cite{coq}.  In this system, constructive definitions of processes such as those listed above are formulated in a rich language based on dependent types, designed for the purpose of theorem proving.  Once the properties of these definitions are verified, they are refined to efficiently executable code.  The refinement process and the proofs linking the two models are both significant engineering efforts based on the Coq Effective Algebra Libary \cite{coqeal}. Neither of these efforts is required in our formalization, since functional instantiation establishes both the theorems and the executable code in one simple step.

\section{Vector Space Axioms}\label{space}

The following encapsulation characterizes the vector space {\tt V} over the field {\tt F}:

\begin{small}
\begin{verbatim}
(encapsulate (((vp *) => *) ((v+ * *) => *) ((v0) => *) ((v- *) => *) ((v* * *) => *)
              ((vbasis0) => *) ((vcoords0 *) => *))
  ...
  (defun vlistnp (x n)
    (if (zp n) (null x) (and (consp x) (vp (car x)) (vlistnp (cdr x) (1- n)))))
  (defun vcomb (flist vlist)
    (if (consp flist)
        (v+ (v* (car flist) (car vlist)) (vcomb (cdr flist) (cdr vlist)))
      (v0)))
  (defun vdim () (len (vbasis0)))
  (defthmd posp-vdim (posp (vdim)))
  (defthm vlistnp-basis0 (vlistnp (vbasis0) (vdim)))
  (defthm flistnp-vcoords0 (implies (vp x) (flistnp (vcoords0 x) (vdim))))
  (defthm vbasis0-spans (implies (vp x) (equal (vcomb (vcoords0 x) (vbasis0)) x)))
  (defthmd vbasis0-lin-indep
    (implies (and (flistnp c (vdim)) (equal (vcomb c (vbasis0)) (v0)))
	     (equal (flistn0 (vdim)) c)))
)
\end{verbatim}
\end{small}
Elements of {\tt V} and {\tt F} are called {\it vectors} and {\it scalars}, respectively.  The constrained functions include the following:

\begin{itemize}
\item {\tt vp}: a predicate that recognizes vectors;
\item {\tt v0}: a constant function that returns the zero vector;
\item {\tt v-}: the unary additive inverse;
\item {\tt v+} and {\tt v*}: the binary operations of vector addition and multiplication by a scalar.
\end{itemize}
The associated exported theorems (elided above, along with the local definitions) include the closure properties of the operations along with the other standard vector space axioms, which guarantee that the space forms an abelian group under {\tt v+} and that the associative and distributive properties of {\tt v*} are satisfied.

Finite dimensionality is formalized by means of two additional constrained functions:
\begin{itemize}
\item {\tt vbasis0}: a nullary function that returns a list of vectors called the {\it canonical basis} of {\tt V};
\item {\tt vcoords0}: a unary function that returns the list of {\it coordinates} of a given vector with respect to this basis.
\end{itemize}
The encapsulation also defines three functions:
\begin{itemize}
\item {\tt vlistnp}: a predicate that recognizes a list of vectors, called a {\it vlist}, of a specified length;
\item {\tt vcomb}: a function that computes a {\it linear combination} of a vlist determined a list of scalar coefficients;
\item {\tt vdim}: the length of {\tt vbasis0}, which is the {\it dimension} of {\tt V}.
\end{itemize}
Four additional axioms pertaining to the canonical basis are exported:
\begin{itemize}
\item {\tt posp-vdim}: this ensures that {\tt V} is a nontrivial vector space.  The only reason for this assumption is that it simplifies a number of results that relate the properties of {\tt V} to matrices over {\tt F}, which would otherwise require this as a hypothesis.
\item {\tt vlistnp-vbasis0}: the canonical basis is a vlist;
\item {\tt vbasis0-spans}: every vector {\tt x} is a linear combination of {\tt (vbasis0)} with coefficients given by {\tt (vcoords0 x)};
\item {\tt vbasis0-lin-indep}: if a linear combination of {\tt (vbasis0)} evaluates to {\tt v0}, then all coefficients are {\tt f0}.
\end{itemize}
As a consequence of the last axiom, the list of coordinates of a vector is unique:

\begin{small}
\begin{verbatim}
(defthmd vcoords0-unique
  (implies (and (vp x) (flistnp c (vdim)) (equal (vcomb c (vbasis0)) x))
           (equal (vcoords0 x) c)))
\end{verbatim}
\end{small}

We shall sometimes abbreviate the constants {\tt (v0)}, {\tt (vbasis0)}, and {\tt (vdim)} as {\tt v0}, {\tt vbasis0}, {\tt vdim}, respectively.  When the meaning is clear, we may abbreviate {\tt (v0)} or {\tt (f0)} as 0.

\section{Linear Independence and Bases}\label{vindepp}

The property of the canonical basis {\tt vbasis0} expressed by the final axiom above is known as {\it linear independence}.  We shall define an algorithmic function that determines whether a given vlist {\tt l} is linearly independent and another that, in the event that it is not, returns a nontrivial list of scalars {\tt c} such that {\tt (vcomb c l)} = {\tt v0}.

We begin with a cursory review of some concepts of Part II to which we refer throughout this paper.  Given an {\tt m}$\times${\tt n} matrix {\tt a}, let {\tt ar = (row-reduce a)} and {\tt p = (row-reduce-mat a)}.  Then {\tt p} is an invertible {\tt m}$\times${\tt m} matrix, {\tt (fmat* p a)} = {\tt ar}, and {\tt ar} is in reduced row-echelon form.  The row-rank of {\tt a} is the number of nonzero rows of {\tt ar}.  The indices 0, $\ldots$, {\tt n} - 1 are partitioned into two subsets: the {\it leading indices}, {\tt (lead-inds ar)}, include the index of the leading 1 of each nonzero row of {\tt ar}; and the {\it free indices}, {\tt (free-inds ar n)}, consist of the remaining indices.

Let {\tt l} be a vlist of length {\tt m}.  We first define the {\tt m} $\times$ {\tt vdim} {\it coordinate matrix} of {\tt l} with respect to the canonical basis, each row of which is the list of coordinates of the corresponding member of {\tt l}:

\begin{small}
\begin{verbatim}
  (defun vcoord-mat (l)
    (if (consp l)
        (cons (vcoords0 (car l)) (vcoord-mat (cdr l)))
      ()))
\end{verbatim}
\end{small}
It may be shown that the coordinates of any linear combination {\tt (vcomb c l)} of {\tt l} may be derived by multiplying the row matrix of {\tt c} by the coordinate matrix of {\tt l} and extracting the first (and only) row of the product:

\begin{small}
\begin{verbatim}
  (defthmd vcoords0-vcomb
    (implies (and (posp m) (vlistnp l m) (flistnp c m))
             (equal (vcoords0 (vcomb c l))
                    (car (fmat* (list c) (vcoord-mat l))))))
\end{verbatim}
\end{small}
This is the basis of our definition of linear independence.  Let {\tt a = (vcoord-mat l)} and let {\tt ar} and {\tt p} be as defined above.  We define {\tt l} to be linearly independent if the row-rank of {\tt a} is the maximum value {\tt m}:

\begin{small}
\begin{verbatim}
  (defund vindepp (l) (equal (row-rank (vcoord-mat l)) (len l)))
  (defund vdepp (l) (not (vindepp l)))
\end{verbatim}
\end{small}
Suppose {\tt (vdepp l)}.  To confirm that the definition has the intended meaning, we must show that {\tt v0} is a nontrivial linear combination of {\tt l}.  The list of required coefficients is the final row of {\tt p}:

\begin{small}
\begin{verbatim}
  (defun vdep-coeffs (l) (nth (1- (len l)) (row-reduce-mat (vcoord-mat l))))
\end{verbatim}
\end{small}
Let {\tt c = (vdep-coeffs l)}.  By {\tt vcoords-vcomb},

\begin{small}
\begin{verbatim}
  (vcoords0 (vcomb c l)) = (car (fmat* (list c) a))
                         = (nth (1- m) (fmat* p a))
                         = (nth (1- m) ar)
                         = (flistn0 (vdim)),
\end{verbatim}
\end{small}
which implies {\tt (vcomb c l) = v0}, as required:

\begin{small}
\begin{verbatim}
  (defthmd vdepp-vcomb-v0
    (implies (and (posp m) (vlistnp l m) (vdepp l))
             (let ((c (vdep-coeffs l)))
               (and (flistnp c m)
                    (not (equal c (flistn0 m)))
                    (equal (vcomb c l) (v0))))))
\end{verbatim}
\end{small}
Note that this result, along with the axiom {\tt vbasis0-lin-indep}, ensures that the canonical basis is a linearly independent list:

\begin{small}
\begin{verbatim}
  (defthm vindepp-vbasis0 (vindepp (vbasis0)))
\end{verbatim}
\end{small}
We must also prove that if {\tt (vindepp l)}, then {\tt v0} is not a nontrivial linear combination of {\tt l}, i.e, if {\tt (flistnp c m)} and {\tt (car (fmat* (list c) a))} = {\tt (flistn0 (vdim))}, then {\tt c = (flistn0 m)}.  We first show that this holds if {\tt a} is replaced by {\tt ar}.  Assume {\tt (car (fmat* (list c) ar))} = {\tt (flistn0 (vdim))} and let {\tt i} $<$ {\tt m} and {\tt j} = {\tt (nth i (lead-inds ar))}.  Then

\begin{small}
\begin{verbatim}
  (v0) = (nth j (car (fmat* (list c) ar)))
       = (entry 0 j (fmat* (list c) ar))
       = (fdot c (col j ar))
       = (nth i c)
\end{verbatim}
\end{small}
(since {\tt (col j ar)} has a 1 at index {\tt i} and zeroes elsewhere) and it follows that {\tt c} = {\tt (flistn0 m)}.

Now suppose {\tt (vcomb c l) = v0}.  Let {\tt p'} = {\tt (inverse-mat p)} and {\tt c'} = {\tt (car (fmat* (list c) p'))}.  Then

\begin{small}
\begin{verbatim}
  (fmat* (list c') ar) = (fmat* (fmat* (list c) p') ar)
                       = (fmat* (list c) (fmat* p' ar))
                       = (fmat* (list c) a)
                       = (flistn0 (vdim)).
\end{verbatim}
\end{small}
Therefore, {\tt c' = (flistn0 m)}, which implies

\begin{small}
\begin{verbatim}
  (list c) = (fmat* (list (flistn0 m)) p) = (list (flistn0 m))
\end{verbatim}
\end{small}
and we have the following:

\begin{small}
\begin{verbatim}
(defthm vindepp-vcomb
  (implies (and (natp m) (vlistnp l m) (vindepp l) (flistnp c m)
                (equal (vcomb c l) (v0)))
           (equal c (flistn0 m))))
\end{verbatim}
\end{small}

Note that if {\tt m} $>$ {\tt vdim}, then since {\tt (fmatp a m (vdim))}, {\tt (row-rank a)} $\leq$ {\tt vdim} $<$ {\tt m}, i.e., {\tt (vdepp l)}:

\begin{small}
\begin{verbatim}
  (defthmd vdepp-if->-vdim
    (implies (and (natp m) (> m (vdim)) (vlistnp l m))
             (vdepp l)))
\end{verbatim}
\end{small}

Let {\tt l} be a linearly independent list of vectors and let {\tt x} be a vector such that {\tt (cons x l)} is linearly dependent.  We shall construct a list of scalars
{\tt (vcoords x l)} such that {\tt x} = {\tt (vcomb (vcoords x l) l)}.  By {\tt vdepp-vcomb-v0},  we have a list {\tt c} = {\tt (vdep-coeffs (cons x b))} such that

\begin{small}
\begin{verbatim}
  (vcomb c (cons x l)) = (v+ (v* (car c) x) (vcomb (cdr c) l)) = v0.
\end{verbatim}
\end{small}
Since {\tt l} is linearly independent, we cannot have {\tt (car c)} = 0, and therefore,

\begin{small}
\begin{verbatim}
  x = (vcomb (flist-scalar-mul (f- (f/ (car c))) (cdr c)) l).
\end{verbatim}
\end{small}
Thus, we define

\begin{small}
\begin{verbatim}
  (defund vcoords (x l)
    (let ((c (vdep-coeffs (cons x l))))
      (flist-scalar-mul (f- (f/ (car c))) (cdr c))))
\end{verbatim}
\end{small}
and we have

\begin{small}
\begin{verbatim}
  (defthmd vdepp-vcomb
    (implies (and (vlistnp l n) (natp n) (vp x) (vindepp l) (vdepp (cons x l)))
             (and (flistnp (vcoords x l) n)
                  (equal (vcomb (vcoords x l) l) x))))
\end{verbatim}
\end{small}
Conversely, suppose  {\tt x} is a linear combination of {\tt l}, say {\tt  x = (vcomb c l)}.  Let {\tt c'} = {\tt (cons (f- (f1)) c)}.
Then {\tt (vcomb c' (cons x l))} = {\tt (v+ (v* (f- (f1)) x)}, {\tt (vcomb c l))} = {\tt (v+ (v- x) x)} = {\tt v0}, and by {\tt vindepp-vcomb},
{\tt (vdepp (cons x l))}:

\begin{small}
\begin{verbatim}
  (defthmd vcomb-vdepp
    (implies (and (vlistnp l n) (flistnp c n) (natp n))
             (vdepp (cons (vcomb c l) l))))
\end{verbatim}
\end{small}

While the constructive definition of linear independence has advantages, an equivalent formulation using defun-sk will be useful:

\begin{small}
\begin{verbatim}
  (defun-sk vindepp-sk (l)
    (forall (c)
      (implies (and (flistnp c (len l)) (equal (vcomb c l) (v0)))
               (equal c (flistn0 (len l))))))
  (defthmd vindepp-equivalence
    (implies (and (natp m) (vlistnp l m))
             (iff (vindepp-sk l) (vindepp l))))
  (defund vdepp-sk (l) (not (vindepp-sk l)))
\end{verbatim}
\end{small}
The main motivation for this equivalent formulation is that it will facilitate functional instantiation of lemmas pertaining to linear independence.  Direct functional instantiation of any lemma that refers to a function that depends on {\tt vindepp} would require definitions analogous to those of {\tt vindepp} and all of its supporting functions, including those pertaining to row reduction.  Functional instantiation of the following, for example, is much simpler (see {\tt vdepp-sk-if->-sdim} in Section~\ref{subspaces}):

\begin{small}
\begin{verbatim}
  (defthmd vdepp-sk-if->-dim
    (implies (and (natp m) (> m (vdim)) (vlistnp l m))
             (vdepp-sk l)))
\end{verbatim}
\end{small}

We define a basis of {\tt V} to be a linearly independent list of {\tt vdim} vectors:

\begin{small}
\begin{verbatim}
  (defund vbasisp (l) (and (vlistnp l (vdim)) (vindepp l)))
\end{verbatim}
\end{small}
Obviously, the canonical basis is a basis.  If {\tt b} is any basis, then by {\tt vdepp-if->-vdim}, for any vector {\tt x}, the list {\tt (cons x b)} is linearly dependent,
and therefore, by {\tt vdepp-vcomb}, {\tt b} spans the space:

\begin{small}
\begin{verbatim}
  (defthmd vbasis-spans
    (implies (and (vbasisp b) (vp x))
             (and (flistnp (vcoords x b) (vdim))
                    (equal (vcomb (vcoords x b) b) x))))
\end{verbatim}
\end{small}

We shall show that any linearly independent list of vectors may be extended to a vbasis.  To this end, given a linearly independent list {\tt l} with {\tt (len l)} = {\tt m} $<$ {\tt vdim},  we shall construct a vector {\tt (vunspanned l)} that is not a linear combination of {\tt l}.  Let {\tt a}, {\tt ar}, {\tt p}, and {\tt p'} be defined as in Section~\ref{vindepp}.  We may define {\tt (vunspanned l)} to be a member of {\tt vbasis0} that corresponds to any of the free indices of {\tt ar}.  We arbitrarily select the vbasis element corresponding to the first of these indices:

\begin{small}
\begin{verbatim}
  (defund vunspanned (l)
    (nth (car (free-inds (row-reduce (vcoord-mat l)) (vdim)))
         (vbasis0)))
\end{verbatim}
\end{small}
Let {\tt u = (vunspanned l)}.  Suppose {\tt (flistnp c m)} and {\tt u = (vcomb c l)}.  Let {\tt c' = (car (fmat* (list c) p'))}.  Then

\begin{verbatim}
     (car (fmat* (list c') ar)) = (car (fmat* (list c) a)) = (vcoords0 u). 
\end{verbatim}
Let {\tt i} $<$ {\tt m} and {\tt j = (nth i (lead-inds ar))}.  Then

\begin{verbatim}
  (nth i c') = (nth j (car (fmat* (list c') ar))) = (nth j (vcoords0 u)) = (f0),
\end{verbatim}
and hence {\tt c' = (flistn0 m)}, which implies {\tt (vcoords0 u) = (flistn0 (vdim))}, a contradiction.

\begin{small}
\begin{verbatim}
  (defthmd vunspanned-not-vcomb
    (implies (and (posp m) (< m (vdim))
                  (vlistnp l m) (vindepp l) (flistnp c m))
             (not (equal (vunspanned l) (vcomb c l)))))
\end{verbatim}
\end{small}
We now invoke {\tt vdepp-vcomb}:

\begin{small}
\begin{verbatim}
  (defthmd vindepp-cons-vunspanned
    (implies (and (vlistnp l m) (vindepp l) (posp m) (< m (vdim)))
             (vindepp (cons (vunspanned l) l))))
\end{verbatim}
\end{small}
The extension of l to a vbasis is constructed recursively:

\begin{small}
\begin{verbatim}
  (defun extend-to-basis (l)
    (if (and (vlistnp l (len l)) (vindepp l) (< (len l) (vdim)))
        (extend-to-basis (cons (vunspanned l) l))
      l))
\end{verbatim}
\end{small}
The following is proved by induction:

\begin{small}
\begin{verbatim}
  (defthmd vbasisp-extend-to-basis
    (implies (and (vlistnp l n) (posp n) (vindepp l))
             (vbasisp (extend-to-basis l))))
\end{verbatim}
\end{small}

\section{Linear Transformations}\label{trans}

Our formalization of linear transformations is based on two additional encapsulations.  The first is a vector space {\tt W}, essentially the same as {\tt V}, but with the functions renamed {\tt wp}, {\tt w+}, {\tt w0}, {\tt w-}, {\tt w*}, etc.  All definitions and lemmas pertaining to {\tt V} are readily adapted to {\tt W}.  The second is a generic linear transformation {\tt lin} mapping {\tt V} to {\tt W}:

\begin{small}
\begin{verbatim}
(encapsulate (((lin *) => *))
  (local (defun lin (x) (declare (ignore x)) (w0)))
  (defthm lin-val
    (implies (vp x) (wp (lin x))))
  (defthm lin-v0
    (equal (lin (v0)) (w0)))
  (defthm lin-v+
    (implies (and (vp x) (vp y))
             (equal (lin (v+ x y)) (w+ (lin x) (lin y)))))
  (defthm lin-v*
    (implies (and (fp c) (vp x))
             (equal (lin (v* c x)) (w* c (lin x))))))
\end{verbatim}
\end{small}
We define the list of images under {\tt lin} of a list of vectors in {\tt V}:

\begin{small}
\begin{verbatim}
(defun lin-list (l)
  (if (consp l)
      (cons (lin (car l)) (lin-list (cdr l)))
    ()))
\end{verbatim}
\end{small}
The following formula for the image of a linear combination is a consequence of the axioms:

\begin{small}
\begin{verbatim}
(defthmd lin-vcomb
  (implies (and (natp n) (vlistnp l n) (flistnp c n))
           (equal (lin (vcomb c l)) (wcomb c (lin-list l)))))
\end{verbatim}
\end{small}
Any linear transformation may be computed by matrix multiplication.  The matrix of {\tt lin} with respect to the canonical bases is the {\tt vdim}$\times${\tt wdim} matrix defined as follows:

\begin{small}
\begin{verbatim}
   (defund lin-mat () (wcoord-mat (lin-list (vbasis0))))
\end{verbatim}
\end{small}

Let {\tt x} be a vector in {\tt V}.  The coordinates of {\tt (lin x)} may be computed by multiplying the coordinate list of {\tt x} by {\tt lin-mat}.  To prove this, let  {\tt c = (vcoords0 x)}. By {\tt vbasis0-spans}, {\tt x = (vcomb c (vbasis0))}, and by {\tt lin-vcomb}, {\tt (lin x)} = {\tt (wcomb c (lin-list (wbasis0)))}.  Consequently, by {\tt wcoords0-wcomb},

\begin{small}
\begin{verbatim}
   (wcoords0 (lin x)) = (wcoords0 (wcomb c (wbasis0)))
                      = (car (fmat* (list c) (wcoord-mat (wbasis0))))
                      = (car (fmat* (list (vcoords0 x)) (lin-mat)))
\end{verbatim}
\end{small}
and we have

\begin{small}
\begin{verbatim}
  (defthmd lin-mat-lin
    (implies (and (vp x))
             (equal (wcoords0 (lin x))
                    (car (fmat* (list (vcoords0 x)) (lin-mat))))))
\end{verbatim}
\end{small}

Injectivity and surjectivity are naturally defined with Skolem functions:

\begin{small}
\begin{verbatim}
  (defun-sk lin-injective-p ()
    (forall (x)
      (implies (and (vp x) (equal (lin x) (w0)))
               (equal x (v0)))))

  (defchoose lin-preimage x (y) (and (vp x) (equal (lin x) y)))
  (defun-sk lin-surjective-p ()
    (forall (y)
      (implies (wp y)
               (and (vp (lin-preimage y))
                    (equal (lin (lin-preimage y)) y)))))
\end{verbatim}
\end{small}

It is easily shown, as a consequence of {\tt lin-vcomb}, that if {\tt lin} is injective and {\tt l} is a linearly independent list of vectors in {\tt V}, then {\tt (lin-list l)} is also linearly independent:

\begin{small}
\begin{verbatim}
  (defthmd lin-injective-vindepp-windepp
    (implies (and (lin-injective-p) (natp n) (vlistnp l n) (vindepp l))
             (windepp (lin-list l))))
\end{verbatim}
\end{small}
Now suppose {\tt lin} is injective and {\tt vdim} $>$ {\tt wdim}.  Then

\begin{small}
\begin{verbatim}
  (len (lin-list (vbasis0))) = (len (vbasis0)) = dimv > dimw.
\end{verbatim}
\end{small}
By {\tt wdepp-if->-dim}, {\tt (lin-list (vbasis0))} is linearly dependent, but since {\tt vbasis0} is linearly independent, this is contradicted by {\tt lin-injective-vindepp-windepp}.  Thus, we have

\begin{small}
\begin{verbatim}
  (defthmd injection-dim-<= (implies (lin-injective-p) (<= (vdim) (wdim))))
\end{verbatim}
\end{small}

Next, we show that if {\tt lin} is injective, then {\tt lin} is surjective iff {\tt vdim} = {\tt wdim}.  Let {\tt l} = {\tt (lin-list (vbasis0))}.  By {\tt lin-injective-vindepp-windepp}, {\tt l} is linearly independent.  Suppose {\tt vdim} = {\tt wdim} and let {y} be in {\tt V}.  Since

\begin{small}
\begin{verbatim}
   (len (cons y l))} = vdim + 1 = wdim + 1 > wdim,
\end{verbatim}
\end{small}
{\tt (cons y l)} is linearly dependent by {\tt wdep-if->-dim}.  By wdepp-wcomb and lin-vcomb,

\begin{small}
\begin{verbatim}
    y = (wcomb (wcoords y l) l) = (lin (vcomb (wcoords y l) (vbasis0))),
\end{verbatim}
\end{small}
and hence, {\tt lin} is surjective.

On the other hand, suppose lin is surjective and {\tt vdim} $<$ {\tt wdim}.  Let {\tt y = (wunspanned l)}, {\tt x} = {\tt (lin-preimage y)}, and {\tt c} = {\tt (vcoords x (vbasis0))}.  By {\tt wp-wunspanned}, {\tt (wp y)}, {\tt (vp x)}, and {\tt (lin x) = y}.  By {\tt vbasisp-vbasis0} and {\tt vbasis-spans}, {\tt (flistnp c (vdim))} and {\tt x = (vcomb c (vbasis0))}.  By {\tt lin-vcomb}, {\tt y = (wcomb c l)}, contradicting {\tt wunspanned-not-wcomb}.

\begin{small}
\begin{verbatim}
  (defthmd injection-surjection-dim-=
    (implies (lin-injective-p)
             (iff (lin-surjective-p)
                  (equal (vdim) (wdim)))))
\end{verbatim}
\end{small}

Finally, in the event that {\tt lin} is both injective and surjective, we shall define an inverse linear transformation from {\tt W} to {\tt V}.  We could simply verify that the function {\tt lin-preimage} satisfies the required properties of such an inverse, but a constructive definition will be more useful.

Let {\tt a = (lin-mat)}.  It may be shown that if {\tt lin} is injective, then {\tt (row-rank a) = vdim}:

\begin{small}
\begin{verbatim}
  (defthmd row-rank-lin-mat
    (implies (lin-injective-p)
             (equal (row-rank (lin-mat))
                    (vdim))))
\end{verbatim}
\end{small}
Thus, if if {\tt lin} is also surjective, then since {\tt vdim = wdim}, {\tt a} is invertible.  We define
\begin{small}
\begin{verbatim}
  (defund lin-inv (y)
    (vcomb (car (fmat* (list (wcoords0 y)) (inverse-mat (lin-mat))))
           (vbasis0)))
\end{verbatim}
\end{small}
It is easily verified that {\tt lin-inv} is a linear transformation, i.e., it satisfies the exported properties of the encapsulation of {\tt lin}.  It remains to prove that if {\tt (wp y)}, then {\tt (lin (lin-inv y)) = y}.  Let {\tt x = (lin-inv y)} and {\tt a' = (inverse-mat a)}.  Then

\begin{small}
\begin{verbatim}
   (wcoords0 (lin x)) = (car (fmat* (list (vcoords0 x)) a))
                      = (car (fmat* (list (car (fmat* (list (wcoords0 y)) a'))) a))
                      = (car (fmat* (fmat* (list (wcoords0 y)) a') a))
                      = (car (fmat* (list (wcoords0 y)) (fmat* a' a)))
                      = (car (list (wcoords0 y))
                      = (wcoords0 y)
\end{verbatim}
\end{small}
which implies {\tt (lin x) = y}.  Thus, we have

\begin{small}
\begin{verbatim}
  (defthmd lin-lin-inv
    (implies (and (lin-injective-p)
                  (lin-surjective-p)
                  (wp y))
             (let ((x (lin-inv y)))
               (and (vp x)
                    (equal (lin x) y)))))
\end{verbatim}
\end{small}

\section{Subspaces}\label{subspaces}

Informally, a {\it subspace} of {\tt V} is is a subset of {\tt V} that forms a vector space under the operations of {\tt V}.  In our formalization, in order to specify a subspace, we must define a recognizer that refines the predicate {\tt vp} and prove that it satisfies various closure properties.  

We constrain a predicate {\tt sp} that recognizes a subspace of {\tt V}.  Informally, we shall refer to this subspace as {\tt S}:

\begin{small}
\begin{verbatim}
(encapsulate (((sp *) => *))
  (local (defun sp (x) (vp x)))
  ;; Subset:
  (defthm sp-vp (implies (sp x) (vp x)))
  ;; Zero vector:
  (defthm sp-v0 (sp (v0)))
  ;; Closure:
  (defthm sp-v- (implies (sp x) (sp (v- x))))    
  (defthm s+closed (implies (and (sp x) (sp y)) (sp (v+ x y))))  
  (defthm s*closed (implies (and (fp c) (sp x)) (sp (v* c x)))))
\end{verbatim}
\end{small}
We must also define a basis of {\tt S}.  This may be done using a Skolem function:

\begin{small}
\begin{verbatim}
  (defchoose sunspanned x (l) (and (sp x) (vindepp (cons x l))))
  (defun sbasis0-aux (l)
    (let ((x (sunspanned l)))
      (if (and (slistnp l (len l)) (sp x) (vindepp (cons x l)))
          (sbasis0-aux (cons x l))
        l)))
  (defund sbasis0 () (sbasis0-aux ()))
\end{verbatim}
\end{small}
The dimension of {\tt S} is the length of this basis:

\begin{small}
\begin{verbatim}
  (defun sdim () (len (sbasis0)))
\end{verbatim}
\end{small}
Linear independence of {\tt sbasis0} follows from the definition:

\begin{small}
\begin{verbatim}
  (defun slistnp (x n)
    (if (zp n)
        (null x)
      (and (consp x)
           (sp (car x))
           (slistnp (cdr x) (1- n)))))
  (defthm vindepp-sbasis0
    (and (slistnp (sbasis0) (sdim))
         (vindepp (sbasis0))))
  (defthmd sbasis0-lin-indep
    (implies (and (flistnp c (sdim)) (equal (vcomb c (sbasis0)) (v0)))
             (equal (flistn0 (sdim)) c)))
\end{verbatim}
\end{small}
It follows from {\tt cdepp-vcomb} that {\tt sbasis0} spans {\tt S}:

\begin{small}
\begin{verbatim}
  (defund scoords0 (x) (vcoords x (sbasis0)))
  (defthm flistnp-scoords0
    (implies (sp x) (flistnp (scoords0 x) (sdim))))
  (defthm sbasis0-spans
    (implies (sp x)
             (equal (vcomb (scoords0 x) (sbasis0))
                    x)))
\end{verbatim}
\end{small}

Note that we have allowed for the possibilty that {\tt S} is trivial. i.e., that {\tt sdim} = 0, but we have verified analogs of all of the axioms of V with the exception of {\tt sdim} $>$ 0.  Thus, any result proven for V may be functionally instantiated for S under this assumption.

For example, we can prove an analog of {\tt vdepp-if->-vdim}: every list of vectors of {\tt S} of length exceeding {\tt sdim} is linearly dependent.  As noted in Section~\ref{vindepp}, deriving this directly by functional instantiation of {\tt vdepp-if->-vdim} would be difficult because of the complicated definition of {\tt vindepp}.  Instead, we functionally instantiate {\tt not-vindepp-sk-if->-dim}:

\begin{small}
\begin{verbatim}
  (defthmd vdepp-sk-if->-sdim
    (implies (and (> (sdim) 0) (natp m) (> m (sdim)) (slistnp l m))
             (vdepp-sk l)))
\end{verbatim}
\end{small}
Now combine this with {\tt vindepp-equivalence}:

\begin{small}
\begin{verbatim}
  (defthmd vdepp-if->-sdim
    (implies (and (> (sdim) 0) (natp m) (> m (sdim)) (slistnp l m))
             (vdepp l)))
\end{verbatim}
\end{small}

This last result is critical in proving that the dimension of a subspace is well-defined, i.e., that any two bases have the same length.  To that end, we introduce a second basis {\tt sbasis1} for {\tt S}:

\begin{small}
\begin{verbatim}
  (encapsulate (((sbasis1) => *) ((scoords1 *) => *))
    (local (defun sbasis1 () (sbasis0)))
    (local (defun scoords1 (x) (scoords0 x)))
    (defun sdim1 () (len (sbasis1)))
    (defthmd slistnp-sbasis1 (slistnp (sbasis1) (sdim1)))
    (defthmd flistnp-scoords1
      (implies (and (posp (sdim)) (sp x)) (flistnp (scoords1 x) (sdim1))))
    (defthmd sbasis1-spans
      (implies (and (posp (sdim)) (sp x))
               (equal (vcomb (scoords1 x) (sbasis1)) x)))
    (defthm vindepp-sbasis1 (vindepp (sbasis1))))
\end{verbatim}
\end{small}
Our objective is to prove that {\tt sdim1} = {\tt sdim}.  This holds trivially when either value is 0:

\begin{small}
\begin{verbatim}
  (defthmd sdim-sdim1-0 (iff (= (sdim) 0) (= (sdim1) 0)))
\end{verbatim}
\end{small}
For the remaining case, we prove the following in the same way that we proved {\tt vdepp-if->-sdim}:

\begin{small}
\begin{verbatim}
  (defthmd vdepp-if->-sdim1
    (implies (and (> (sdim1) 0) (natp m) (> m (sdim1)) (slistnp l m))
             (vdepp l)))
\end{verbatim}
\end{small}
Now combine {\tt vdepp-if->-sdim}, {\tt vdepp-if->-sdim1}, {\tt vindepp-sbasis0}, and {\tt vindepp-sbasis1}:

\begin{small}
\begin{verbatim}
  (defthmd sdim-well-defined (= (sdim1) (sdim)))
\end{verbatim}
\end{small}

\section{Kernel and Image of a Linear Transformation}\label{kernel}

Two important subspaces are the kernel and image of a linear transformation.  We shall provide an algorithmic definition of a basis for each of these subspaces in the case of the generic linear transformation {\tt lin} and prove that the sum of their dimensions is the dimension {\tt vdim} of the domain {\tt V}.

The kernel of {\tt lin} consists of the elements of {\tt V} that are mapped to 0:

\begin{small}
\begin{verbatim}
  (defund in-kernel-p (x) (and (vp x) (equal (lin x) (w0))))
\end{verbatim}
\end{small}
The subspace axioms are readily verified.  We shall construct a basis for the kernel, {\tt kbasis}, by relating it to the solution space of a homogeneous system of linear equations. 

Let {\tt (vp x)}.  By {\tt lin-mat-lin}, {\tt (in-kernel-p x)} iff the following equation holds:

\begin{small}
\begin{verbatim}
   (fmat* (row-mat (vcoords0 x)) (lin-mat)) = (row-mat (flistn0 (wdim))).
\end{verbatim}
\end{small}
Let {\tt a = (transpose-mat (lin-mat))}.  Taking the transpose of both sides of the above equation yields

\begin{small}
\begin{verbatim}
   (fmat* a (col-mat (vcoords0 x))) = (col-mat (flistn0 (wdim))).
\end{verbatim}
\end{small}
Thus, {\tt x} is in the kernel iff {\tt (vcoords0 x)} is a solution of the homogeneous system of linear equations with coordinate matrix {\tt a}, which is recognized by the predicate {\tt sol0p}:

\begin{small}
\begin{verbatim}
  (defthmd in-kernel-p-sol0p
    (implies (vp x)
             (iff (in-kernel-p x)
                  (sol0p (vcoords0 x) (transpose-mat (lin-mat))))))
\end{verbatim}
\end{small}
Let {\tt ar = (row-reduce a)}, {\tt q = (row-rank a)}, {\tt l = (lead-inds ar)} and {\tt f = (free-inds ar vdim)}.  Then {\tt (len l) = q} and {\tt (len f) = vdim - q}.
In {\tt "reduction.lisp"}, we provide a test that characterizes these solutions by expressing their entries at indices that belong to {\tt l} as functions of entries at indices in {\tt f}.
Specifically, it is shown that if {\tt (flistnp x (vdim))}, then {\tt (sol0p x a)} iff for all {\tt k} $<$ {\tt q},

\begin{small}
\begin{verbatim}
   (nth (nth k l) x) = (f- (fdot-select f (nth k ar) x)
\end{verbatim}
\end{small}
This characterization motivates the definition of the basis {\tt kbasis} as a list of length {\tt (len f)}, each member of which corresponds to a member of {\tt f}.

Given {\tt j} in {\tt f}, we first define the coordinate list {\tt c} with respect to {\tt vbasis0} of the kbasis element corresponding to {\tt j}.  For 0 $\leq$ {\tt i} $<$ {\tt vdim}, {\tt (nth i c)} = {\tt (kbasis-coord i j)}, which is defined as follows:

\begin{itemize}
\item [(a)] If {\tt i} is in {\tt l}, say {\tt i = (nth k l)}, then {\tt (nth i c)) = (f- (entry k j ar))};
\item [(b)] If {\tt i = j}, then {\tt (nth i c)} = 1;
\item [(c)] If {\tt i} is in {\tt f} and {\tt i} $\neq$ {\tt j}, then {\tt (nth i c)} = 0.
\end{itemize}

\begin{small}
\begin{verbatim}
  (defund kbasis-coord (i j)
    (let* ((ar (row-reduce (transpose-mat (lin-mat))))
           (l (lead-inds ar)))
      (if (member i l)
          (f- (entry (index i l) j ar))
        (if (= i j)
            (f1)
          (f0)))))
\end{verbatim}
\end{small}
Thus, {\tt c = (kbasis-elt-coords j)}, defined as follows:

\begin{small}
\begin{verbatim}
  (defun kbasis-coords-aux (i j)
    (if (posp i)
        (append (kbasis-coords-aux (1- i) j)
                (list (kbasis-coord (1- i) j)))
      ()))
  (defund kbasis-coords (j) (kbasis-coords-aux (vdim) j))
\end{verbatim}
\end{small}
It follows from the definition that {\tt (sol0p (kbasis-coords j) a)}.

The basis is defined as follows:

\begin{small}
\begin{verbatim}
  (defun kbasis-aux (f)
    (if (consp f)
        (cons (vcomb (kbasis-coords (car f)) (vbasis0))
              (kbasis-aux (cdr f)))
      ()))
  (defund kbasis ()
    (let ((ar (row-reduce (transpose-mat (lin-mat)))))
      (kbasis-aux (free-inds ar (vdim)))))
\end{verbatim}
\end{small}
Note that its length is the length of {\tt f}:

\begin{small}
\begin{verbatim}
  (defund kdim () (len (kbasis)))
  (defthmd kdim-val
    (equal (kdim)
           (len (free-inds (row-reduce (transpose-mat (lin-mat))) (vdim)))))
\end{verbatim}
\end{small}

It is not difficult to show that {\tt kbasis} is a linearly independent list of kernel elements:

\begin{small}
\begin{verbatim}
  (defun klistnp (x n)
    (if (zp n)
        (null x)
      (and (consp x)
           (in-kernel-p (car x))
           (klistnp (cdr x) (1- n)))))
  (defthm klistnp-kbasis (klistnp (kbasis) (kdim)))
  (defthmd vindepp-kbasis (vindepp (kbasis)))
\end{verbatim}
\end{small}

To prove that {\tt kbasis} spans the kernel, we define the following coordinate function:

\begin{small}
\begin{verbatim}
  (defun kcoords-aux (x f)
    (if (consp f)
        (cons (nth (car f) (vcoords0 x))
              (kcoords-aux x (cdr f)))
      ()))
  (defund kcoords (x)
     (let* ((ar (row-reduce (transpose-mat (lin-mat))))
            (f (free-inds ar (vdim))))
       (kcoords-aux x f)))
\end{verbatim}
\end{small}
The first requirement of this function is trivial:

\begin{small}
\begin{verbatim}
  (defthm flistnp-kcoords
    (implies (in-kernel-p x) (flistnp (kcoords x) (kdim))))
\end{verbatim}
\end{small}
Another immediate consequence of the definition:

\begin{small}
\begin{verbatim}
  (defthmd nth-kcoords
     (let* ((ar (row-reduce (transpose-mat (lin-mat))))
            (f (free-inds ar (vdim))))
       (implies (and (natp i) (< i (kdim)))
                (equal (nth i (kcoords x))
                       (nth (nth i f) (vcoords0 x))))))
\end{verbatim}
\end{small}
We must show that if {\tt (in-kernel-p x)}, then {\tt (vcomb (kcoords x) (kbasis)) = x}.  Let {\tt y} = {\tt (vcomb (kcoords x) (kbasis)}.  By {\tt vbasis0-spans}, it suffices to show that {\tt (vcoords0 y) = (vcoords0 x)}.  But since each leading index coordinate of a kernel element is determined by its free index coordinates, it suffices to show that for all {\tt j} in {\tt f}, {\tt (nth j (vcoords0 y)) = (nth j (vcoords0 x))}.  To prove this, we need only instantiate {\tt nth-vcomb-kbasis} with {\tt i = (index j f)} and {\tt c = (kcoords x)}:

\begin{small}
\begin{verbatim}
    (nth j (vcoords0 y)) = (nth (nth i f) (vcoords0 (vcomb (kcoords x) (kbasis))))
                         = (nth i (kcoords x))
                         = (nth j (vcoords0 x)).
\end{verbatim}
\end{small}
and the claim follows:

\begin{small}
\begin{verbatim}
  (defthm kbasis-spans
    (implies (in-kernel-p x)
             (equal (vcomb (kcoords x) (kbasis))
                    x)))
\end{verbatim}
\end{small}

Next, we consider the image of {\tt lin}.  Its elements are recognized by the following predicate:

\begin{small}
\begin{verbatim}
  (defund in-image-p (x)
    (let ((p (lin-preimage x)))
      (and (vp p) (equal (lin p) x))))
\end{verbatim}
\end{small}
The subspace axioms are easily verified.  We shall show that the dimension of the image is the difference {\tt vdim - kdim}:

\begin{small}
\begin{verbatim}
  (defun idim () (- (vdim) (kdim)))
\end{verbatim}
\end{small}
The first step in the construction of a basis for the image is to extend {\tt kbasis} to a basis for V, using the constructive function {\tt extend-to-basis} of Section~\ref{vindepp}:

\begin{small}
\begin{verbatim}
  (defund extend-kbasis ()
    (if (posp (kdim))
        (extend-to-basis (kbasis))
      (vbasis0)))
  (defthmd vbasisp-extend-kbasis (vbasisp (extend-kbasis)))
\end{verbatim}
\end{small}
The image basis consists of the images of the first {\tt idim} members of the extended basis:

\begin{small}
\begin{verbatim}
  (defund ibasis () (lin-list (firstn (idim) (extend-kbasis))))
\end{verbatim}
\end{small}
Clearly, this is a list of elements of the image:

\begin{small}
\begin{verbatim}
  (defun ilistnp (x n)
    (if (zp n)
        (null x)
      (and (consp x)
           (in-image-p (car x))
           (ilistnp (cdr x) (1- n)))))
  (defthm ilistnp-ibasis (ilistnp (ibasis) (idim)))
\end{verbatim}
\end{small}
To show that {\tt ibasis} is linearly dependent, suppose {\tt (flistnp c (idim))} and {\tt (wcomb c (ibasis))} = 0. Let {\tt l = (firstn (idim) (extend-kbasis))}.  Then

\begin{small}
\begin{verbatim}
   (lin (vcomb c l)) = (wcomb c (lin-list l)) = (wcomb c (ibasis)) = w0,
\end{verbatim}
\end{small}
i.e., {\tt (in-kernel-p (vcomb c l))}.  Let {\tt d = (kcoords (vcomb c l))}.  By {\tt kbasis-spans}, {\tt (vcomb c l) = (vcomb d (kbasis))}.  It follows that

\begin{small}
\begin{verbatim}
   (vcomb (append c (flist-minus d)) (extend-kbasis)) = 0.
\end{verbatim}
\end{small}
Since {\tt kbasis} is linearly independent, {\tt (append c (flist-minus d)) = (flistn0 (vdim))}, which implies {\tt c = (flistn0 (idim))}.  Thus, {\tt ibasis} is linearly independent:

\begin{small}
\begin{verbatim}
  (defthmd ibasis-lin-indep (windepp (ibasis)))
\end{verbatim}
\end{small}

It remains to show that {\tt ibasis} spans the image.  We define the coordinate function as follows:

\begin{small}
\begin{verbatim}
  (defund icoords (x) (firstn (idim) (vcoords (lin-preimage x) (extend-kbasis))))
  (defthm flistnp-icoords
    (implies (in-image-p x) (flistnp (icoords x) (idim))))
\end{verbatim}
\end{small}
If {\tt (in-image-p x)}, then by {\tt vbasis-spans} and {\tt lin-v+},

\begin{small}
\begin{verbatim}
   x = (lin (lin-preimage x))
     = (lin (vcomb (vcoords (lin-preimage x) (extend-kbasis)) (kbasis)))
     = (lin (v+ (vcomb (firstn (idim) (vcoords (lin-preimage x) (extend-kbasis)))
                       (firstn (idim) (extend-kbasis)))
                (vcomb (nthcdr (idim) (vcoords (lin-preimage x) (extend-kbasis)))
                       (nthcdr (idim) (extend-kbasis)))))
     = (w+ (lin (vcomb (firstn (idim) (vcoords (lin-preimage x) (extend-kbasis)))
                       (firstn (idim) (extend-kbasis))))
           (lin (vcomb (nthcdr (idim) (vcoords (lin-preimage x) (extend-kbasis)))
                       (nthcdr (idim) (extend-kbasis))))).
\end{verbatim}
\end{small}
The first term of this sum, by {\tt lin-vcomb} and the definitions od {\tt icoords} and {\tt ibasis}, is

\begin{small}
\begin{verbatim}
   (lin (vcomb (firstn (idim) (vcoords (lin-preimage x) (extend-kbasis)))
               (firstn (idim) (extend-kbasis))))
     = (lin (vcomb (icoords x) (firstn (idim) (extend-kbasis))))
     = (wcomb (icoords x) (lin-list (firstn (idim) (extend-kbasis))))
     = (wcomb (icoords x) (ibasis))
\end{verbatim}
\end{small}
 and the second, by the definition of {\tt kbasis} and the lemma {\tt klistnp-kbasis}, is

\begin{small}
\begin{verbatim}
   (lin (vcomb (nthcdr (idim) (vcoords (lin-preimage x) (extend-kbasis)))
               (nthcdr (idim) (extend-kbasis))))
     = (lin (vcomb (nthcdr (idim) (vcoords (lin-preimage x) (extend-kbasis)))
                   (kbasis)))
     = w0.
\end{verbatim}
\end{small}
Thus, {\tt x = (w+ (wcomb (icoords x) (ibasis)) (w0)) = (wcomb (icoords x) (ibasis))}.

\begin{small}
\begin{verbatim}
(defthm ibasis-spans
  (implies (in-image-p x)
           (equal (wcomb (icoords x) (ibasis))
                  x)))
\end{verbatim}
\end{small}

\section{Conclusion}\label{conclusion}

The companion paper on field theory~\cite{fields} may be viewed as a case study in the utility of the results of this paper on vector spaces.  If a field {\tt e} is an extension of a field {\tt f}, then {\tt e} is a vector space over {\tt f}; the extension is said to be finite if the vector space is finite-dimensional.  If this dimension is {\tt n}, then for any element {\tt x} of {\tt e}, the lemma {\tt vdepp-vcomb-v0} of Section~\ref{vindepp} provides a linear combination of the first {\tt n} + 1 powers of {\tt x} with value 0, i.e, a polynomial of degree {\tt n} over {\tt f} of which {\tt x} is a root, and therefore a proof that every finite field extension is algebraic.  Moreover, the constructive nature of the lemma leads to an executable definition of the required polynomial.  This is realized through simple functional instantiation, in contrast to the extensive engineering effort documented in~\cite{coqeal}.

Further applications of these results will appear in an anticipated sequel on Galois theory.  For example, the constructive definition of the inverse of a linear transformation (Section~\ref{trans}) provides an executable definition of the inverse operator of the Galois group.  Eventually, we plan to develop a formal algorithm for factoring polynomials over algebraic number fields, which will depend on the construction of a basis of the kernel of a linear transformation (Section~\ref{kernel}) as a key ingredient.

As noted in Section~\ref{intro}, our formalization of linear algebra will continue with a sequel on eigenvectors and characteristic polynomials.  The main reason for suspending the linear algebra effort while working on field theory is that the former requires a formalization of polynomial rings, which is a by-product of the latter.  Part IV is planned for the next ACL2 workshop.

\bibstyle{eptcs}
\bibliographystyle{eptcs}
\bibliography{workshop}

\begin{thebibliography}{10}
\providecommand{\bibitemdeclare}[2]{}
\providecommand{\surnamestart}{}
\providecommand{\surnameend}{}
\providecommand{\urlprefix}{Available at }
\providecommand{\url}[1]{\texttt{#1}}
\providecommand{\href}[2]{\texttt{#2}}
\providecommand{\urlalt}[2]{\href{#1}{#2}}
\providecommand{\doi}[1]{doi:\urlalt{https://doi.org/#1}{#1}}
\providecommand{\eprint}[1]{arXiv:\urlalt{https://arxiv.org/abs/#1}{#1}}
\providecommand{\bibinfo}[2]{#2}

\bibitemdeclare{misc}{lean}
\bibitem{lean}
\bibinfo{author}{Jeremy \surnamestart Avigad\surnameend} \&
  \bibinfo{author}{Patrick \surnamestart Massot\surnameend}:
  \emph{\bibinfo{title}{Mathematics in Lean}}.
\newblock
  \urlprefix\url{https://avigad.github.io/mathematics_in_lean/mathematics_in_lean.pdf}.

\bibitemdeclare{article}{coq}
\bibitem{coq}
\bibinfo{author}{Guillaume \surnamestart Cano\surnameend},
  \bibinfo{author}{Cyril \surnamestart Cohen\surnameend},
  \bibinfo{author}{Maxime \surnamestart D\'{e}n\`{e}s\surnameend},
  \bibinfo{author}{Anders \surnamestart M{\"o}rtberg\surnameend} \&
  \bibinfo{author}{Vincent \surnamestart Siles\surnameend}
  (\bibinfo{year}{2016}): \emph{\bibinfo{title}{Formalized Linear Algebra over
  Elementary Divisor Rings in Coq}}.
\newblock {\slshape \bibinfo{journal}{Logical Methods in Computer Science}}
  \bibinfo{volume}{12}(\bibinfo{number}{2}), \doi{10.2168/LMCS-12(2:7)2016}.

\bibitemdeclare{inproceedings}{coqeal}
\bibitem{coqeal}
\bibinfo{author}{Maxime \surnamestart D\'{e}n\`{e}s\surnameend},
  \bibinfo{author}{Anders \surnamestart M{\"o}rtberg\surnameend} \&
  \bibinfo{author}{Vincent \surnamestart Siles\surnameend}
  (\bibinfo{year}{2012}): \emph{\bibinfo{title}{A Refinement-Based Approach to
  Computational Algebra in Coq}}.
\newblock In: {\slshape \bibinfo{booktitle}{3rd International Conference on
  Interactive Theorem Proving}}, \bibinfo{address}{Princeton, U.S.A.},
  \doi{10.1007/978-3-642-32347-8_7}.

\bibitemdeclare{inproceedings}{gonthier}
\bibitem{gonthier}
\bibinfo{author}{Georges \surnamestart Gonthier\surnameend}
  (\bibinfo{year}{2011}): \emph{\bibinfo{title}{Point-Free, Set-Free
  Computational Linear Algebra in Coq}}.
\newblock In: {\slshape \bibinfo{booktitle}{2nd International Conference on
  Interactive Theorem Proving}}, \bibinfo{address}{Nijmegen, The Netherlands},
  \doi{10.1007/978-3-642-22863-6_10}.

\bibitemdeclare{article}{harrison}
\bibitem{harrison}
\bibinfo{author}{John \surnamestart Harrison\surnameend}
  (\bibinfo{year}{2013}): \emph{\bibinfo{title}{The HOL Light Theory of
  Euclidean Space}}.
\newblock {\slshape \bibinfo{journal}{Journal of Automated Reasonong}}
  \bibinfo{volume}{50}(\bibinfo{number}{2}), \doi{10.1007/s10817-012-9250-9}.

\bibitemdeclare{inproceedings}{isabelle}
\bibitem{isabelle}
\bibinfo{author}{Steven \surnamestart Obua\surnameend} (\bibinfo{year}{2005}):
  \emph{\bibinfo{title}{Proving Bounds for Real Linear Programs in
  Isabelle/HOL}}.
\newblock In: {\slshape \bibinfo{booktitle}{Proceedings of the 18th
  International Conference onTheorem Proving in Higher Orcer Logics}},
  \bibinfo{address}{Oxford, U.K.}, \doi{10.1007/11541868_15}.

\bibitemdeclare{article}{mizar}
\bibitem{mizar}
\bibinfo{author}{Piotr \surnamestart Rudnicki\surnameend},
  \bibinfo{author}{Christoph \surnamestart Schwartzweller\surnameend} \&
  \bibinfo{author}{Andrzej \surnamestart Trybulec\surnameend}
  (\bibinfo{year}{2001}): \emph{\bibinfo{title}{Commutative Algebra in the
  Mizar System}}.
\newblock {\slshape \bibinfo{journal}{Journal of Symbolic Computation}}
  \bibinfo{volume}{32}(\bibinfo{number}{1}), \doi{10.1006/jsco.2001.0456}.

\bibitemdeclare{inproceedings}{groups1}
\bibitem{groups1}
\bibinfo{author}{David~M. \surnamestart Russinoff\surnameend}
  (\bibinfo{year}{2022}): \emph{\bibinfo{title}{A Formalization of Finite Group
  Theory}}.
\newblock In: {\slshape \bibinfo{booktitle}{ACL2 2022: 17th International
  Workshop on the ACL2 Theorem Prover and its Applications}},
  \bibinfo{address}{Austin, Texas}, \doi{10.4204/EPTCS.359.10}.

\bibitemdeclare{inproceedings}{groups2}
\bibitem{groups2}
\bibinfo{author}{David~M. \surnamestart Russinoff\surnameend}
  (\bibinfo{year}{2023}): \emph{\bibinfo{title}{A Formalization of Finite Group
  Theory: Part II}}.
\newblock In: {\slshape \bibinfo{booktitle}{ACL2 2023: 18th International
  Workshop on the ACL2 Theorem Prover and its Applications}},
  \bibinfo{address}{Austin, Texas}, \doi{10.4204/EPTCS.393.4}.

\bibitemdeclare{inproceedings}{groups3}
\bibitem{groups3}
\bibinfo{author}{David~M. \surnamestart Russinoff\surnameend}
  (\bibinfo{year}{2023}): \emph{\bibinfo{title}{A Formalization of Finite Group
  Theory: Part III}}.
\newblock In: {\slshape \bibinfo{booktitle}{ACL2 2023: 18th International
  Workshop on the ACL2 Theorem Prover and its Applications}},
  \bibinfo{address}{Austin, Texas}, \doi{10.4204/EPTCS.393.5}.

\bibitemdeclare{inproceedings}{linear1}
\bibitem{linear1}
\bibinfo{author}{David~M. \surnamestart Russinoff\surnameend}
  (\bibinfo{year}{2025}): \emph{\bibinfo{title}{A Formalization of Elementary
  Linear Algebra: Part I}}.
\newblock In: {\slshape \bibinfo{booktitle}{ACL2 2025: 19th International
  Workshop on the ACL2 Theorem Prover and its Applications}},
  \bibinfo{address}{Austin, Texas}, \doi{10.4204/EPTCS.423.1}.

\bibitemdeclare{inproceedings}{linear2}
\bibitem{linear2}
\bibinfo{author}{David~M. \surnamestart Russinoff\surnameend}
  (\bibinfo{year}{2025}): \emph{\bibinfo{title}{A Formalization of Elementary
  Linear Algebra: Part II}}.
\newblock In: {\slshape \bibinfo{booktitle}{ACL2 2025: 19th International
  Workshop on the ACL2 Theorem Prover and its Applications}},
  \bibinfo{address}{Austin, Texas}, \doi{10.4204/EPTCS.423.2}.

\bibitemdeclare{inproceedings}{fields}
\bibitem{fields}
\bibinfo{author}{David~M. \surnamestart Russinoff\surnameend}
  (\bibinfo{year}{2026}): \emph{\bibinfo{title}{A Formal Theory of Algebraic
  Field Extensions}}.
\newblock In: {\slshape \bibinfo{booktitle}{ACL2 2026: 20th International
  Workshop on the ACL2 Theorem Prover and its Applications}},
  \bibinfo{address}{Menlo Park, California}.

\end{thebibliography}
\end{document}